%% file: main.tex
\documentclass[a4paper, 10pt, twocolumn]{article} 
\input{gamma26-template}
\usepackage{dblfloatfix} 
\usepackage{lipsum}  
\usepackage[noabbrev]{cleveref}
\usepackage{comment}
\usepackage{amsfonts}
\usepackage[table]{xcolor}
\usepackage{tabularx}
\usepackage{makecell}

\newcolumntype{s}{>{\columncolor[HTML]{grey}} m{5cm}}
\title{
    Updates from NectarCAM, a camera for the Medium-Sized Telescopes of CTAO
}

\author{
	\authorstyle{
    A.~Clément\textcolor{GammaDarkGreen}{\textsuperscript{1}},
    V.~Marandon\textcolor{GammaDarkGreen}{\textsuperscript{2}},
    \onbehalf{\\on behalf of the CTAO NectarCAM Collaboration}}
	\newline\newline
    {\footnotesize
        \textsuperscript{\color{GammaDarkGreen}1}\institution{Université Bordeaux, CNRS, LP2I Bordeaux, UMR 5797, F-
33170 Gradignan, France},
    \footnotesize
    \textsuperscript{\color{GammaDarkGreen}2}\institution{IRFU, CEA, Université Paris-Saclay, F-91191 Gif-sur-Yvette, France}}
}

\date{\today}
\newcommand{\website}{\href{https://plan.events.mpg.de/event/543/}{Proceedings of the 9th Heidelberg Gamma-Ray Symposium}} 

\begin{document}
\sansmath\maketitle
\thispagestyle{fancy}

\lettrineabstract{NectarCAM is a Cherenkov camera designed for the medium-sized telescopes (MSTs) of the Cherenkov Telescope Array Observatory (CTAO) at its Northern site. It is optimized for the detection of very-high-energy gamma rays in the energy range from approximately 80 GeV to 50 TeV. The camera features a modular architecture comprising 1855 pixels, each sampled at 1 GHz, and provides a field of view of $8^{\circ}$.
The first camera has been fully integrated and is currently undergoing extensive performance testing in a dark room at a test bench of CEA Paris-Saclay under varying temperature conditions. In parallel, the integration of additional cameras has begun.
In this contribution, we present the current status of the NectarCAM project along with the latest performance results.}

\section{Introduction}
The Cherenkov Telescope Array Observatory (CTAO) is a next generation very high energy (VHE) gamma-ray observatory, currently under construction. It will observe our sky with its two sites at La Palma in the Canary Islands (Spain), and in the Atacama desert (Chile). With its three sizes of Imaging Atmospheric Cherenkov Telescopes (IACTs), it will be sensitive to energies ranging from tens of GeV to hundreds of TeV. This expects an improvement of about a factor of 10 compared to the current IACTs’ sensitivity range. The sensitivity plots can be found on the CTAO performance website page \cite{ctaoPerformance}.

NectarCAM is a Cherenkov camera planned to be installed on the nine Medium-Sized Telescopes (MST) of the Northern Site of CTAO. Its field of view covers an $8 ^{\circ}$ portion of the sky, and its sensitivity covers gamma rays from 80 GeV and up to 50 TeV. The NectarCAM cameras are assembled, tested, and integrated within CEA-IRFU in Paris-Saclay. In this work we will first describe their hardware components, we will then focus on the testing environment and performance results before concluding with general updates on the project.

\begin{figure}[h]
    \centering
    \includegraphics[width=8cm]{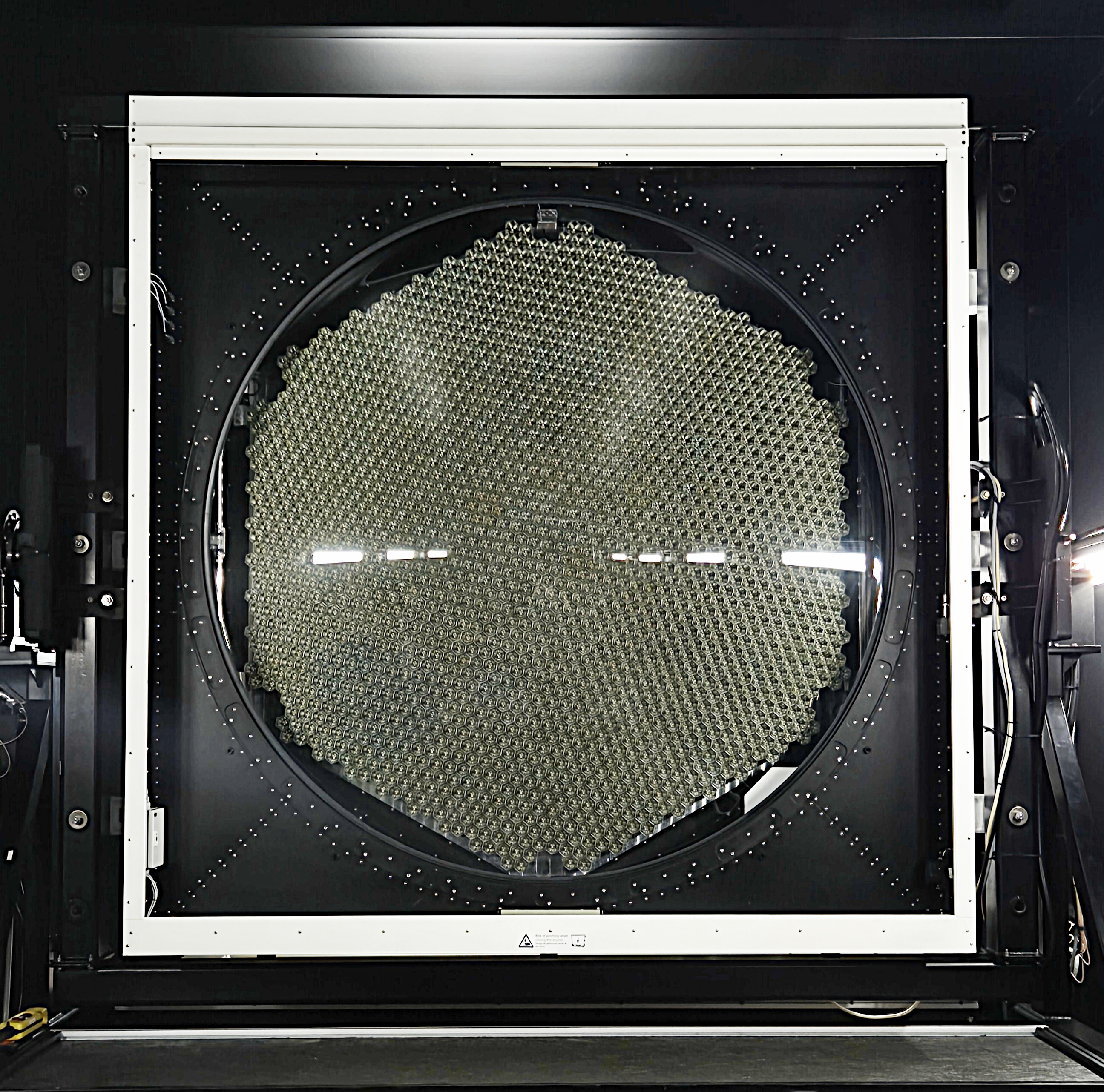}
    \caption{The NectarCAM in the dark room of the test bench at CEA IRFU in Paris Saclay. We can see the 1855 pixels, protected by the window, and the shutter in white.}
    \label{fig:ncam2}
\end{figure}

\section{Description}

\begin{figure}[h]
    \centering
    \includegraphics[width=8cm]{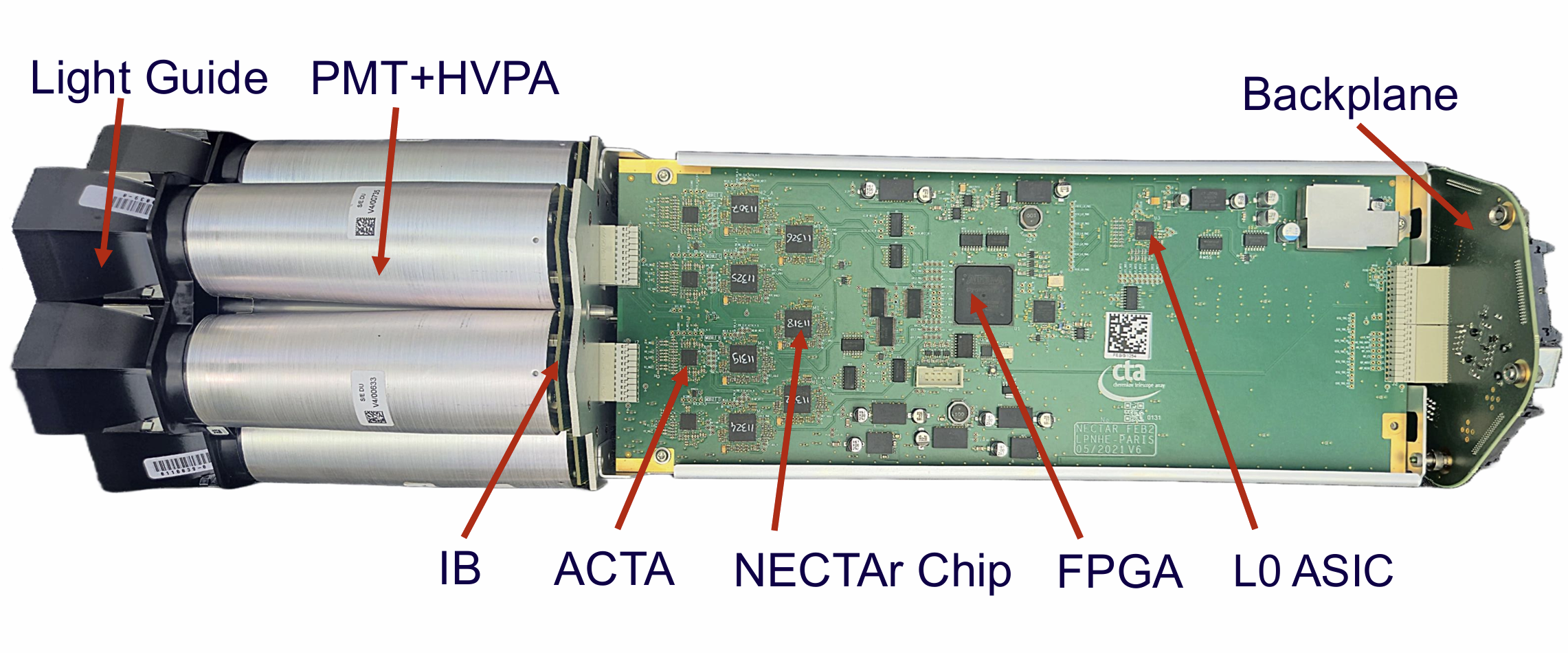}
    \caption{A NectarCAM module with the Focal Plane Module (FPM), the Front End Board (FEB) and the Backplane. The FPM contains the light guides, the PMT and the HVPA. It is connected with the FEB via the IB. The FEB contains the ACTA, the NECTAr Chip, the FPGA and the L0 ASIC. The module is connected to the backplane.}
    \label{fig:module}
\end{figure}

The NectarCAM contains 1855 pixels, each grouped in 265 modules, for a total instrumented area of 4~m$^2$. A module of the detection system (\cref{fig:module}) is made of three distinct parts. 

The first one is the Focal Plane Module (FPM), which includes 7 Photomultiplier Tubes (PMT), equipped with light guides which collect Cherenkov emission. Each PMT is 1.5" (4cm) diameter, made of 1 photocathode and 7 dynodes \cite{tsiahina2021measurement}, where the photoelectron (p.e.) current originating from the incident light is created. 

Each PMT is connected to a High-Voltage and Preamplifier (HVPA) board that supplies the operating voltage and houses the PACTA chip, which splits the anode current into high-gain (HG) and low-gain (LG) readout channels.
The HG is later used for charges up to 200 pe, the LG for charges above, and the two channels combined provide linearity for intensities up to 2000 p.e. 
The signals go inside an Interface Board (IB) which communicates with the second part of the system: the Front-End Board (FEB). The signal from both channels is amplified for a second time with the Amplifier for Cherenkov Telescope Array (ACTA), and is stored in the New Electronics for CTA (NECTAr) chip . This is an Application-Specific Integrated Circuit (ASIC), containing a 1024 cell capacitor network. It samples the incoming HG/LG signal at a 1GHz rate, and its storage is split in half, giving us a $2\times512$ ns analog memory. There is 1 chip for each pixel. While data is stored in the NECTAr Chip, a copy of the HG signal from the ACTA is sent to the L0 ASIC. This ASIC has the role of checking if the signal has exceeded a set threshold. It will send a L0 trigger signal to the backplane (see \cref{fig:module}) which will be used in the trigger logic of the camera. When the camera trigger is accepted by the Trigger Interface Board (TIB), a signal is sent to the Field Programmable Gate Array (FPGA), which asks for the NECTAr to digitize the stored data into Analog-to-Digital Converter (ADC) counts. This process will sample and read out 60 ns numerical waveforms, which will be sent to the camera server via Ethernet. Thanks to the split buffer, the NECTAr can simultaneously store data and read out events ("ping-pong" mode), to help reduce the dead-time\cite{bradascio2024characterization}.

\section{Test Bench Setup}
NectarCAM is tested in a temperature-controlled darkroom. It is a 15 meter long, 5 meter wide and 5 meter high room, equipped with a cooling system that can go down to -15°C. Inside are three sources used for the calibration of the camera, as well as the characterization of its response: 

\begin{itemize}[label=\color{GammaRed}\Large\textbullet]
    \item Flat Field Calibration Light Source (FFCLS):
    The FFCLS is a set of 13 LEDs which flashes light at 390 nm. This is a quasi-flat light source fitted with a holographic diffuser \cite{Chakraborty2026ncamspie} to flatten the light front. The deviation from flatness is at the level of about $2\%$ in standard deviation accross the camera. The intensity of the source can be varied from 1 to 2000 p.e., and the rate can go up to 10 kHz. 
    This source is used to compute flatfield coefficients (to correct the camera response to uniform light), as well as Single Photo Electron (SPE) calibration, to convert ADC into p.e.. It is suitable for internal camera triggers, or external triggers with the help of an optical fiber, sending a signal to the camera for each flash. The FFCLS will be the calibration source used onsite.
    \item Night Sky Background (NSB):
    This source emulates the night sky light with a 519 nm continuous LED source, whose rate has been tested for values up to 1.2 GHz. The NSB source is used to monitor the noise for calibration coefficients computation.
    \item LASER: The LASER source has a FWHM of 52 ps, a wavelength of 373 nm, and its rate is the same as the FFCLS source. It is used to monitor the camera trigger timing creation and stability.
    
\end{itemize}

\section{Thermal tests}

Tests are being conducted as part of the pre-shipment process of each NectarCAM, with a large part devoted to the response of the camera with respect to the external temperature.
Runs are taken with various NSB levels, various FFCLS intensities, and  various temperatures from -10°C to $25^{\circ}$C. In this section, long acquisitions with varying temperature will be be studied, for the NectarCAM qualification model (NectarCAMQM), and the first NectarCAM planned to be onsite (NectarCAM2).

To illustrate our work, we considered a 8 hour night long run with the darkroom stable at 15°C. The acquisition was based on the temperature evolution of the camera at a cold start, from $23^{\circ}$C to $31.2^{\circ}$C, taking into account the average values monitored with the sensor on FEB. To compute the camera's calibration quantities, we first determine the coefficients for each pixel using several thousand events, before averaging them across all the pixels.

Since there is a temperature change, taking into account events inside regular time spans for the computation of the coefficients helps to follow their evolution with respect to time. We interpolate the temperature measurements to match the time bins used to compute the camera-averaged calibration coefficients.
The results presented in this work have been computed using the NectarCAM dedicated package \texttt{nectarchain} \cite{grolleron2023nectarchain, lenain2026nectarchain}.

One key parameter demonstrated here is the gain. For our run analysis, we considered the photostatistic gain \cite{bencheikh1992simple}, which, for one pixel and one gain channel,  is defined as \cite{mikhno2025flatfield}:

\begin{equation}
\centering
g=\frac{\sigma_{x}^2-\sigma_{ped}^2}{\langle x\rangle(1+\beta^2)}
\label{eq:photostat}
\end{equation}

with $\sigma_{x}^2$ being the variance of the charge, $\sigma_{ped}^2$ the variance of the pedestal, $\langle x\rangle$ is the average of the charge, and $\beta$ is the resolution of a SPE. The term $(1+\beta^2)$ derives directly from the Excess Noise Factor (ENF), $\sqrt{(1+\beta^2)}$.
The pixel charge $x$ is given by:
\begin{equation}
    x={x_{raw}-\langle p \rangle}
\end{equation}
$x_{raw}$ is the raw signal which is substracted by the pixel's pedestal $\langle p \rangle$, the average baseline without signal.

\begin{figure}[h!]
    \centering
    \includegraphics[width=8.5cm]{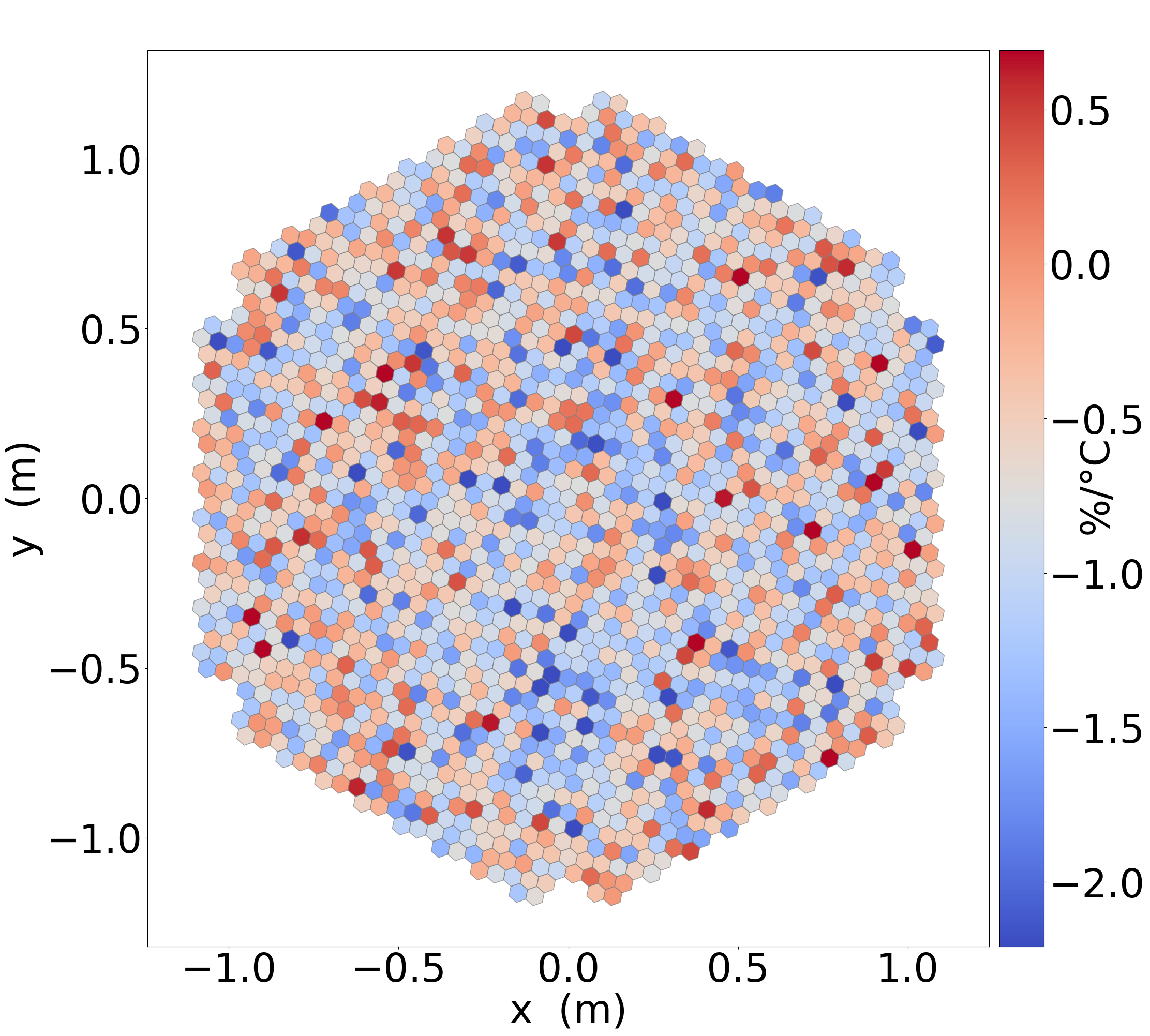}
    \includegraphics[width=8.5cm]{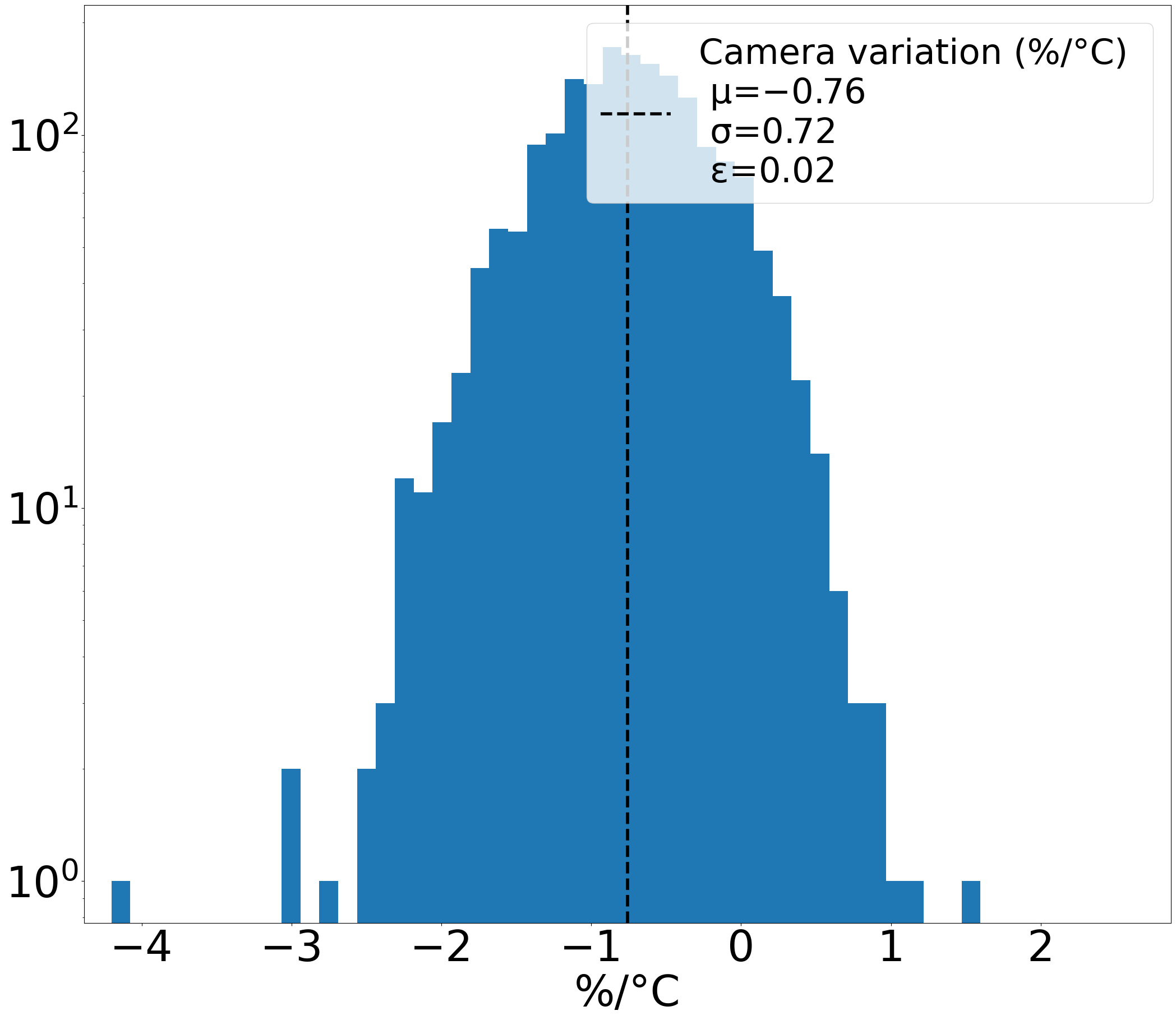}
    \caption{Pixel gain variation in $\%$ per °C in the FEB.
    The top figure shows the average variation for each pixels and the bottom figure the distribution across the camera.}
    \label{fig:gainvar}
\end{figure}

In \cref{fig:gainvar}, we show the gain variation of each pixel with respect to the FEB temperature, and averaged it over the whole camera. We considered the temperature internal to the camera instead of the one monitored in the darkroom to solely assess the variation of the camera components. The camera being a closed system, its temperature evolution is slower than the temperature outside. Moreover, the behaviour of the PMTs, the PACTA and the ACTA can change with it. Thus, the photostatistic gain variation for the pixels was computed with a linear fit with respect to the internal camera temperature. The slopes were normalized with values of the gain at stable temperatures, in this case during the end of the run.

\begin{table*}[!t]
\centering
\begin{tabularx}{\textwidth}{|l||>{\centering\arraybackslash}X|>{\centering\arraybackslash}X|>{\centering\arraybackslash}X|}
    \hline
    \rowcolor{lightgray}
    \thead{Parameter variation\\ ($\%/^{\circ}$C)} & \thead{Stable runs\\ NectarCAMQM} & \thead{Long run\\ NectarCAMQM} & \thead{Long run\\ NectarCAM2} \\
    \hline \hline
    \cellcolor{lightgray}Phostostatistical Gain & $-0.23 \pm 0.015$ & $-0.205 \pm 0.005$ & $-0.21 \pm 0.01$ \\
    \hline
    \cellcolor{lightgray}Charge & $-0.174 \pm 0.12$ & $-0.18 \pm 0.01$ & $-0.22 \pm 0.02$ \\
    \hline
\end{tabularx}
\caption{Comparison table for stable NectarCAMQM runs, a long NectarCAMQM run, and a long NectarCAM2 run. The coefficients here are varying in $\%/^{\circ}$C. The long runs presented in the table are both cold start runs, and the darkroom temperature is stable. }
\label{tab:charge evolution}
\end{table*}
The internal temperature was also considered for the fit of the charge evolution. For this case, it depends also on the FFCLS source, whose temperature varies at almost the same speed as the darkroom. When the target temperature is reached during the acquisition, a linear fit of the charge can also be performed, as the camera is the only object varying in temperature. We are able to compare these tests to other acquisitions done with different fixed darkroom temperatures and a thermalized camera. The results computed from the long runs have been converted with a coefficient of the internal to external temperature dependency. The dynamic temperature long runs were taken (see \cref{tab:charge evolution}) for  NectarCAMQM and NectarCAM2. For both cameras, the variation coefficients are within the orders of magnitude of those computed with stable temperature runs. 

\section{Summary and Project Status}

 In this work we described the main hardware parts of the detection system of one NectarCAM module and its signal processing. We also described the test bench and an instance of the tests that have been performed so far on the camera. We presented results on some of the calibration coefficients for the two integrated NectarCAM.
 
 We currently have most of the hardware elements produced for the nine cameras. Two of them have been fully integrated and tested. The qualification model is the first integrated NectarCAM, but it will be sent later onsite due to hardware improvements. The NectarCAM2 is planned to be commissioned at the Southern site in 2027, to be used as pathfinder for CTAO South. In the future it should be shipped to the Northern Site at La Palma.
 In the meantime, pre-shipment tests are prepared, and the NectarCAM3 is currently under integration. It should be the first NectarCAM installed at La Palma mid 2028.

\section{Acknowledgements}

We acknowledge financial support from the organizations listed here : \url{https://www.ctao.org/for-scientists/library/acknowledgments/}.

\printbibliography[title={References}]

\end{document}

%% file: gamma26-template.tex
\usepackage[british]{babel}
\usepackage{microtype}
\usepackage{amsmath,amsfonts,amsthm}
\usepackage[svgnames,table]{xcolor}
\definecolor{GammaDarkGreen}{rgb}{0.113,0.278,0.2745}
\definecolor{GammaCharcoal}{rgb}{0.0706, 0.0706, 0.0706}
\definecolor{GammaRed}{HTML}{B71325}
\definecolor{GammaGreen}{HTML}{004846}
\usepackage{booktabs}
\usepackage{lastpage}
\usepackage{graphicx}
\usepackage{enumitem}
\setlist{leftmargin=*,itemsep=0.4ex,parsep=0ex,topsep=0.8ex,partopsep=0ex}
\setlist[itemize]{label=\color{GammaRed}$\triangleright$}
\usepackage{sectsty}
\chapterfont{\normalfont\Large\color{GammaRed}}
\sectionfont{\normalfont\Large\color{GammaRed}}
\subsectionfont{\normalfont\large\color{GammaCharcoal}}
\subsubsectionfont{\normalfont\normalsize\color{GammaGreen}}

\usepackage{subfig}

\usepackage{caption}
\DeclareCaptionLabelFormat{abbrevfig}{\color{GammaRed}Fig.\ #2}
\DeclareCaptionLabelFormat{abbrevtab}{\color{GammaRed}Tab.\ #2}
\usepackage[pdftex]{hyperref}
\pdftrailerid{}
\hypersetup{colorlinks=true,linkcolor=GammaDarkGreen,citecolor=GammaDarkGreen,filecolor=GammaDarkGreen,urlcolor=GammaDarkGreen}

\addto\extrasenglish{%
}

\usepackage{geometry}
\usepackage[utf8]{inputenc}
\usepackage[T1]{fontenc}
\IfFileExists{nimbusmononarrow.sty}{\usepackage{nimbusmononarrow}}{}
\usepackage{tgheros}
\usepackage{sansmath}
\usepackage{fancyhdr}
\usepackage{titling}

\newcommand{\authorstyle}[1]{{\large\color{GammaCharcoal}#1}}
\newcommand{\institution}[1]{{\footnotesize\itshape\color{GammaDarkGreen}#1\/}}
\newcommand{\onbehalf}[1]{{\large\color{GammaCharcoal}#1}}

\pretitle{%
    \noindent
    \begin{minipage}[t]{0.63\textwidth}\vspace{20pt}
        \LARGE\color{GammaRed}
}

\posttitle{%
    \end{minipage}%
    \hfill
    \begin{minipage}[t]{0.33\textwidth}\vspace{-50pt}
        \raggedleft
        \includegraphics[width=\linewidth]{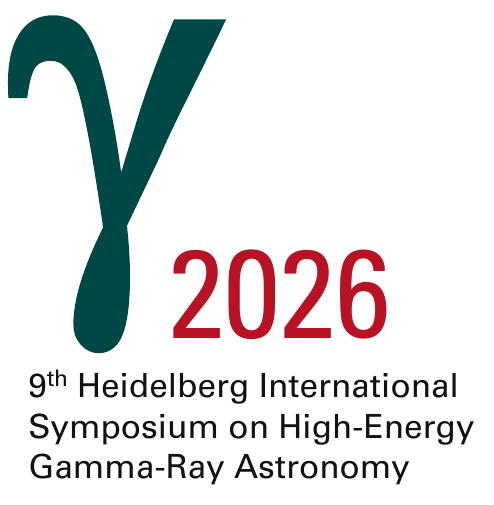}
    \end{minipage}%
}

\preauthor{\color{GammaDarkGreen}}
\postauthor{}
\predate{\begin{flushleft}\large\color{GammaRed}}
\postdate{\par\end{flushleft}}

\usepackage{lettrine}
\usepackage{xstring}
\newcommand{\initial}[1]{\lettrine[lines=2,findent=4pt,nindent=0pt]{\color{GammaRed}\emph{#1}}{}}
\newcommand{\lettrineabstract}[1]{\StrLeft{#1}{1}[\firstletter]\initial{\firstletter}\emph{{\StrGobbleLeft{#1}{1}}}}

\usepackage[backend=bibtex,style=numeric-comp,sorting=none,giveninits=true,citestyle=numeric]{biblatex}
\usepackage[autostyle=true]{csquotes}